# Bound States in the Continuum in an Unpatterned Time-Modulated Medium

Youxiu Yu[1], Yaohe Li[1], Jingjing Zhang[2], Lujun Huang[3], Yongquan Zeng[4], Dongliang Gao[5], Qijie Wang[6], Baile Zhang[7], Francisco J. Garcia-Vidal[8], Yu Luo[1,*], and Hao Hu[1,*]

[1]National Key Laboratory of Microwave Photonics & College of Electronic and Information Engineering, Nanjing University of Aeronautics and Astronautics, Nanjing 211106, China
[2]State Key Laboratory of Millimeter Waves, Southeast University, Nanjing 210096, China
[3]State Key Laboratory of Precision Spectroscopy, School of Physics and Electronic Sciences, East China Normal University Shanghai 200241, China
[4]Electronic Information School, Wuhan University, Wuhan 430072, China
[5]School of Physical Science and Technology, Soochow University, Suzhou 215006, China
[6]School of Electrical and Electronic Engineering, Nanyang Technological University, Singapore 639798, Singapore
[7]School of Physical and Mathematical Sciences, Nanyang Technological University, Singapore 637371, Singapore
[8]Departamento de Física Teórica de la Materia Condensada and Condensed Matter Physics Center (IFIMAC), Universidad Autónoma de Madrid, Madrid E28049, Spain

[*]Email: hao.hu@nuaa.edu.cn (Hao Hu); yu.luo@nuaa.edu.cn (Yu Luo)

**ABSTRACT**. Bound states in the continuum (BICs) are conventionally tied to spatial patterning, which fixes their polarization topology and Q-factor, making them sensitive to fabrication imperfections. Here we show that this constraint can be removed. In an in-plane homogeneous slab under periodic time modulation, a BIC ring emerges at a momentum-bandgap edge. Its continuous rotational symmetry hides the polarization vortex from standard momentum-space diagnosis. Using a non-Hermitian synthetic parameter space, we recover the vortex and reveal its hopping between Floquet radiation channels across Brillouin zones. A slight radial deflection yields quasi-BICs whose Q-factor is tuned solely by the modulation depth. Topological confinement thus becomes a property of temporal modulation itself, decoupling BIC engineering from fabrication tolerance and extending it into pattern-free, dynamically reconfigurable photonics.

## I. INTRODUCTION.

Bound states in the continuum (BICs) are non-radiative resonances embedded within a radiation continuum [1–5], characterized by divergent quality factors (Q-factors) and topological polarization singularities in the momentum space [6,7]. These properties have made BICs a central design principle for low-threshold lasing [8,9], ultrasensitive detection [10,11], vector beam generation [12,13], enhanced nonlinear frequency conversion [14–16], etc [17,18]. Across different categories (including symmetry-protected, Friedrich-Wintgen, Fabry-Perot and accidental BICs) [2,19], however, BICs share a common material prerequisite: they require spatial inhomogeneity (e.g. in terms of photonic crystals, gratings, or metasurfaces), to either open the relevant bandgap or enforce the symmetry that forbids radiation [1,2,19–21]. This spatial lock has two consequences. First, the Q-factor of a quasi-BIC is set by a geometric asymmetry parameter, so its radiative loss is predetermined by the fabricated pattern and structural imperfections add loss that cannot be corrected after fabrication. Second, the polarization vortex that certifies a BIC is diagnosed in a two-dimensional momentum space spanned by the in-plane wavevector. This is a diagnostic that presupposes broken in-plane rotational symmetry.

Time-varying media have recently been pursued as a route to remove this spatial prerequisite [22–25]. Schiller *et al*. took the first step along this route by introducing time-domain BICs in a spatially homogeneous medium under a judiciously designed nonperiodic temporal modulation [26,27]. These states are nonradiative, but their confinement is temporal rather than spatial: they are localized wave packets lacking a single frequency, and therefore do not provide the stationary, divergent Q-factor that defines a space-domain BIC. The complementary direction using a PTC to support a stationary, spatially confined BIC has begun to be explored, but has so far stopped short of that target. Garg *et al*. showed that quasi-BICs supported by spatial scatterers can reduce the modulation strength needed to open a momentum bandgap in a PTC, but the BIC element in that scheme remains a spatially patterned object whose role is to assist the temporal bandgap [28].

The obstacle is not incidental. A slab that is in-plane homogeneous possesses continuous rotational symmetry, so any nonradiative ring is azimuthally degenerate and the momentum-space polarization texture collapses onto a single radial dimension. The standard vortex diagnostic (which is a winding number computed around a closed contour in the two-dimensional momentum plane) becomes undefined not because the topology is absent, but because the plane on which it is usually read out has been reduced to a line.

In this Letter, we show that this diagnostic collapse can be reversed by changing the space in which the topology is read, and that doing so reveals a nonradiative BIC ring in an unpatterned, time-modulated slab. We construct a non-Hermitian synthetic parameter space spanned by the real frequency and an imaginary component added to the background permittivity. In this space, the hidden polarization vortex of the BIC ring reappears with a well-defined topological charge, even though the physical structure has no in-plane spatial pattern. We further find that the vortex is not pinned to a single radiation channel: as the Brillouin-zone index increases, it hops between successive Floquet channels, a relocation dictated by the quasi-energy periodicity of Floquet states and accompanied by an invariance of the Q-factor across zones. Finally, a slight radial deflection from the ring converts the BIC into a quasi-BIC whose Q-factor is tuned over orders of magnitude by the temporal modulation depth alone, with the spatial geometry held fixed.

Our results complete the program initiated by time-domain BICs: if the latter showed that temporal localization can exist without spatial structure, the present work shows that spatial localization with divergent Q can exist without spatial structure as well, using periodicity in time rather than inhomogeneity in space. The polarization-vortex diagnostic, moreover, proves portable to settings where the physical momentum plane is symmetry-reduced, provided one identifies the correct synthetic space, and in that space the vortex acquires a new degree of freedom, its channel index, with no counterpart in spatially patterned BICs. The BIC paradigm need not be anchored to a static geometric pattern. It can be written into the time axis of a homogeneous medium, and read out in a synthetic space that restores the topology that homogeneity alone would hide.

## II. RESULTS

We begin by comparing the configurations, band structures, and BIC eigenvalues in space and time gratings respectively in Figure 1. Without loss of generality, we consider that a space/time grating formed by a dielectric slab has a finite thickness of $h$ along the $x$-axis. Both space and time gratings preserve continuous translational symmetry in the $z$-axis.

In the space grating, the permittivity varies periodically along the $y$-axis but remains stationary in time [Fig. 1(a)]. This spatial periodicity enables momentum transfer by integer multiples of the reciprocal lattice vector, giving rise to two fundamental effects: band folding and Bragg coupling. The former produces the periodicity of the guided mode dispersion in reciprocal space, with successive BZs extending along the wavevector axis. The latter hybridizes guided modes with positive and negative wavevectors, lifting their degeneracy and opening energy bandgaps [Fig. 1(b)]. Symmetry-protected BICs generally arise at band edges in the BZ center (e.g., $k_y=0$) [see the red dot in Fig. 1(b)], where the symmetry of the hybridized guided mode is incompatible with that of the available free-space radiation channels, resulting in vanishing radiative leakage despite the mode residing within the radiation continuum.

In contrast, the permittivity of a time grating is modulated periodically in time but remains in-plane homogeneous [Fig. 1(d)]. By virtue of space-time duality, the temporal periodicity enables energy transfer in integer multiples of the modulation frequency, rendering the guided mode dispersion periodic in frequency space, with successive Floquet BZs extending along the frequency axis [Fig. 1(e)]. The temporal modulation further mediates coupling between positive- and negative-frequency guided modes, giving rise to momentum bandgaps. Analogous to their spatial counterparts, BICs in time gratings also emerge at the band edges of momentum bandgaps.

Compared with their spatial counterparts, BICs in the time grating exhibit two unique features in their eigenvalue spectra. First, BICs in the time grating are naturally isofrequency rings as imposed by in-plane $C_\infty$ symmetry [Fig. 1(f)]. However, in the space grating, BICs are isolated in the momentum domain and the BIC ring has never been found [Fig. 1(c)]. Second, the eigenvalues of the BIC ring are uniformly distributed in the frequency domain with the frequency separation identical to the modulation frequency. In the space grating, on the other hand, BICs are not equally spaced in the frequency domain.

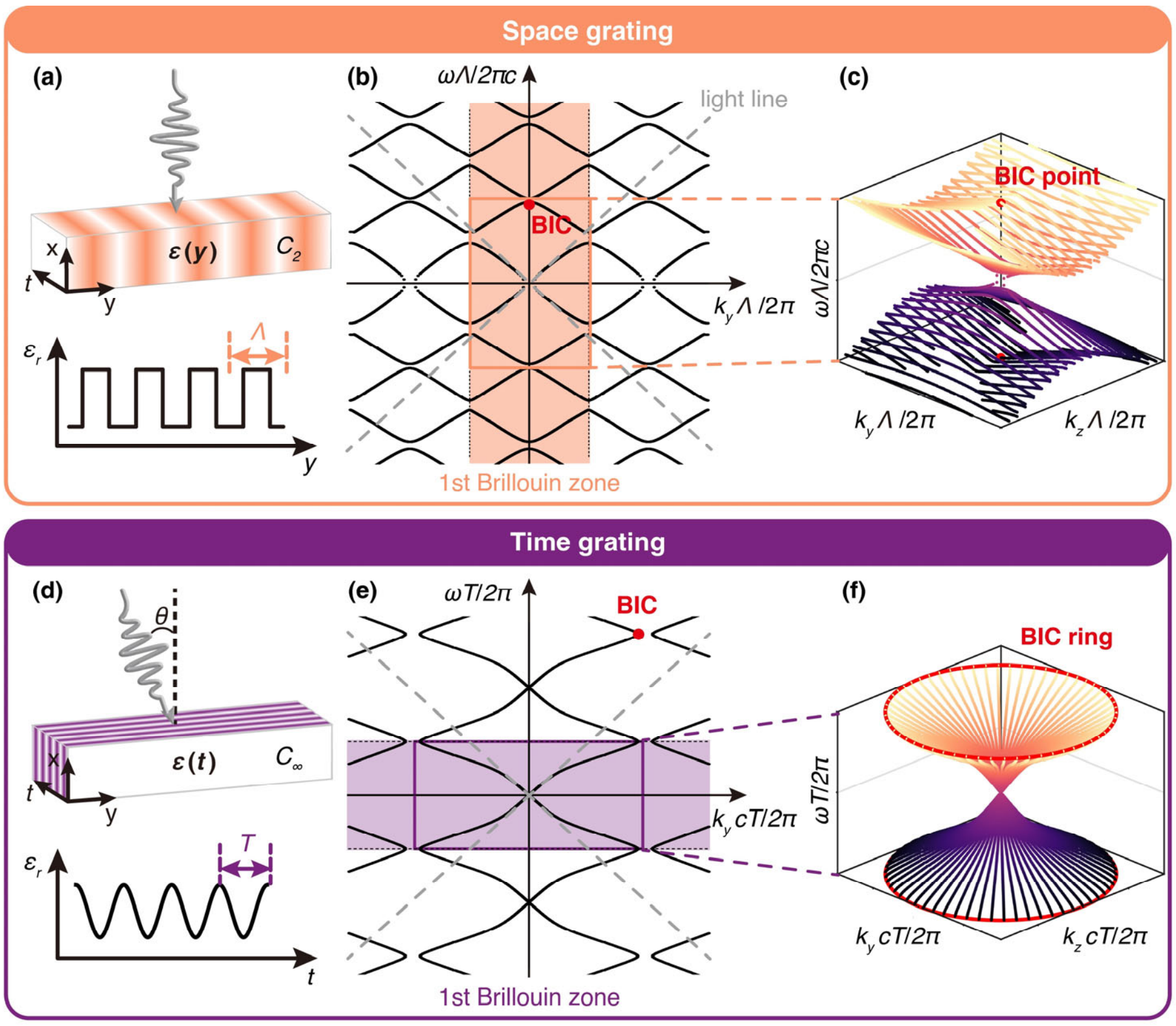

FIG. 1. Conceptual diagram for BIC, illustrating the differences between the space grating and time grating. (a) Schematic of a space grating and its relative permittivity modulation. The permittivity is modulated along the $y$ axis with a period $\Lambda$, and the structure exhibits $C_2$ symmetry. (b) Band structure of the space grating, showing opened energy bandgaps. The orange shaded region indicates the first BZ. (c) Three-dimensional view of the bands enclosed by the orange box in panel (b). (d) Schematic of a time grating and its relative permittivity modulation. Here the permittivity is modulated along the time axis $t$ with a period $T$, and the structure exhibits $C_\infty$ symmetry. (e) Band structure of the time grating, showing opened momentum bandgaps. The purple shaded region indicates the first BZ. (f) Three-dimensional view of the bands enclosed by the purple box in panel (e). In (b) and (e), the gray curves correspond to the light line.

Near the momentum bandgap edge of the time grating, localized Floquet modes decouple from the far-field radiation continuum to form BICs. Specifically, the band structure exhibits a pronounced momentum bandgap [Fig. 2(a)], across which the Q-factor diverges asymptotically as the transverse wavevector $k_y$ approaches the momentum bandgap edge [Fig. 2(b)]. The sharp transition in the Q-factor profile corresponds to the light-cone lines of the higher-order Floquet channels. To uncover the topological origin of this infinite-Q state, we examine its far-field polarization. However, the spatially uniform time grating exhibits $C_\infty$ symmetry, which enforces azimuthal degeneracy across the in-plane wavevector space. Consequently, the momentum dependence collapses onto a single dimension ($k_y$), precluding topological characterization of the BIC in conventional momentum space. Inspired by Ref. [29], we compensate for this dimensional deficit by constructing a non-Hermitian synthetic parameter space $(\varepsilon_{r_0,I},\omega)$ via introducing an imaginary component $\varepsilon_{r_0,I}$ into the unperturbed background permittivity ($\varepsilon_r(t) \rightarrow \varepsilon_r(t) + i\varepsilon_{r0,I}$). By the Floquet-Bloch theorem, the amplitude and phase of the outgoing wave are governed by the complex zero-order Fourier coefficient $c(\varepsilon_{r_0,I},\omega) = \left\langle u_{\varepsilon_{r_0,I},\omega} \right\rangle$, where $u_{\varepsilon_{r_0,I},\omega}$ is the periodic function along the $t$-axis and $\langle \cdot \rangle$ denotes the temporal average over one modulation period (see the Supplemental Material [30]). Mapping $c(\varepsilon_{r_0,I},\omega)$ onto a two-component vector field $\vec{c}(\varepsilon_{r_0,I},\omega) = \mathrm{Re}[c(\varepsilon_{r_0,I},\omega)]\hat{\varepsilon}_{r0,I} + \mathrm{Im}[c(\varepsilon_{r_0,I},\omega)]\hat{\omega}$ in this synthetic space, we evaluate the topological charge $q = \frac{1}{2\pi} \oint_C d\omega \cdot \nabla \phi(\varepsilon_{r_0,I}, \omega)$ from the phase winding of the radiation phase $\phi(\varepsilon_{r_0,I}, \omega)$ along a closed counterclockwise contour $C$. As shown in Fig. 2(c), a distinct polarization vortex of topological charge $q$=-1 forms near the momentum bandgap edge, overlaid on the inverse square of the zero-order radiation amplitude $1/|c_0|^2$. At the vortex center, vector field vanishes, producing a topological singularity, where both the per-channel and total radiated powers drop to zero and the Q-factor diverges [see Fig. S2]. The emergence of this topological singularity leaves distinct signatures in both energy confinement and transmission spectra [Figs. 2(d)–2(f)]. Comparing the cross-sectional field profiles of the in-band and out-of-band modes [Figs. 2(d) and 2(e)] demonstrates that magnetic remains localized within the time grating despite the presence of open radiation channels. Correspondingly, in the transmission spectra [Fig. 2(f)], the resonance narrows progressively as the incidence angle approaches the momentum bandgap edge and vanishes completely at approximately 36.9°. This collapse of the resonance linewidth signifies complete decoupling from the radiation continuum, providing direct spectral confirmation of the BIC.

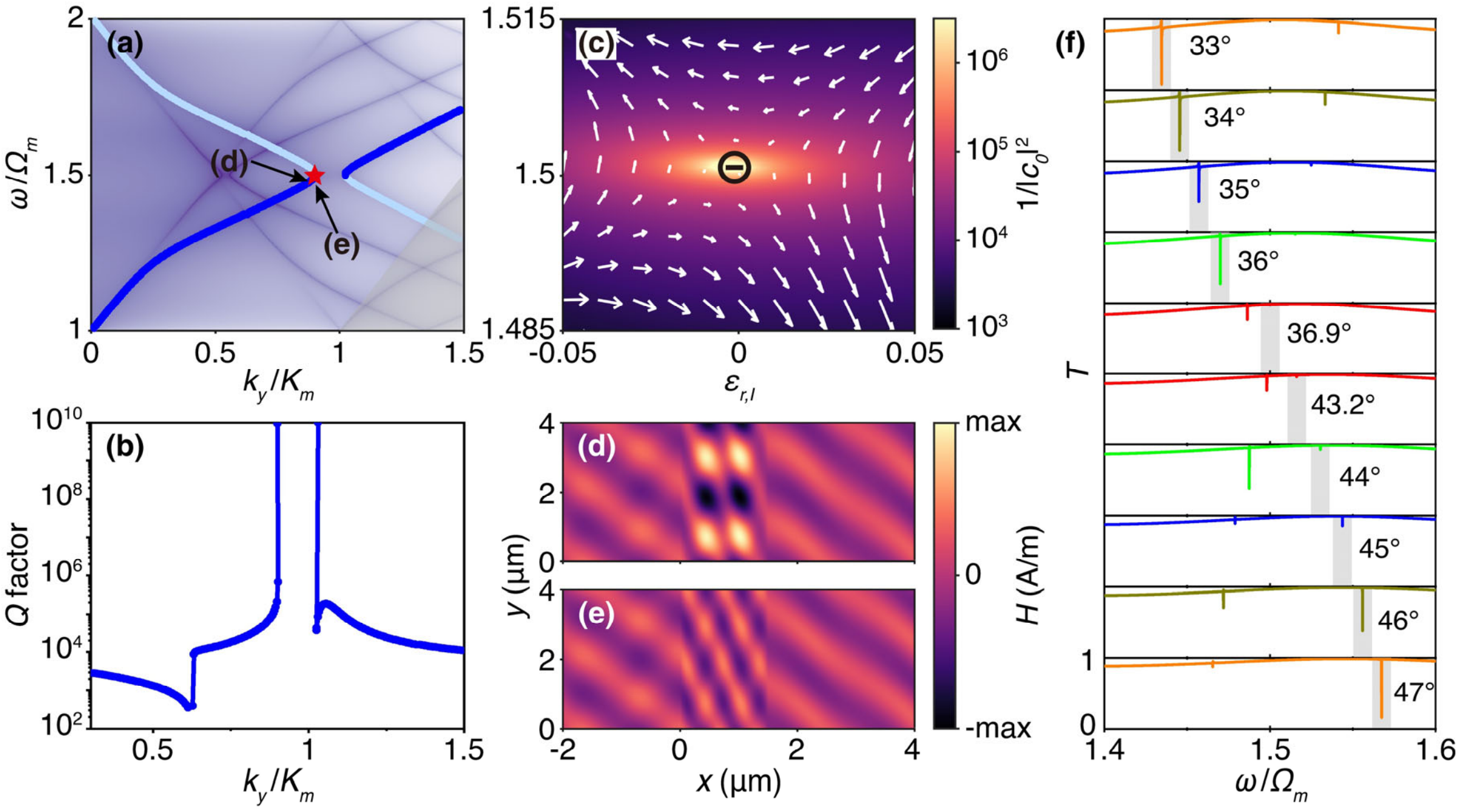

FIG. 2. The formation of BIC near the momentum bandgap edge in a time grating. (a) Band structure of the time grating. (b) The Q-factor as the function of transverse wavevector $k_y$. (c) The vector field of the far-field radiation with the reciprocal of the square of the radiation amplitude as background around the BIC near the momentum bandgap edge in synthetic parameter space. (d) Magnetic field distributions in the band mode at $k_y = 0.876K_m, \omega = 1.476\Omega_m$. (e) Magnetic field distributions off the band mode at $k_y = 0.9K_m, \omega = 1.476\Omega_m$. (f) The transmission spectrum as the function of incident frequency for different incident angles. The permittivity of the time grating is expressed as $\varepsilon_r(t) = \varepsilon_{r0}[1 + M\cos(\Omega_m t)]$, where unperturbed permittivity, modulation depth, and modulation frequency are $\varepsilon_{r0} = 5.25$, $M = 0.2$, $\Omega_m = \pi c 10^6$, respectively. In all figures and below, $K_m = \Omega_m / c$, and the thickness of time grating is 1.5μm.

Discrete temporal translation symmetry replicates the momentum bandgap periodically along the frequency axis, driving a migration of the topological polarization vortices across different Floquet radiation orders in higher-order BZs [Fig. 3(a) and 3(b)]. As marked by the red, orange, and yellow dots in Fig. 3(a), the BICs recur at the same transverse wavevector across successive frequency-domain BZs. Figure 3(b) maps the corresponding far-field polarization vector fields overlaid on the inverse radiation amplitude of the different Floquet channels, where the topological singularity shifts across diffraction orders. Specifically, excitation in the second, third, and fourth BZs locates the topological singularity in the 0th-, -1st-, and -2nd-order Floquet channels, respectively (red, orange, and yellow dots). This vortex hopping phenomenon originates from the quasienergy periodicity of Floquet states [31,32]. In the time-modulated system, the topological singularity is anchored to a fundamental eigenfrequency (e.g., $\omega_0$ ). When the grating is excited in a higher-order BZ at an incident frequency $\omega_{in} = \omega_0 + N\Omega_m$ , the wave undergoes a frequency down-conversion of $-N\Omega_m$ via the -*N*th Floquet harmonic channel to couple resonantly with the singular state at $\omega_0$ . Consequently, the complex far-field radiation amplitudes obey the Floquet harmonic translation identity $c_{-N}(\omega_0 + N\Omega_m) = c_0(\omega_0)$ , which enforces the transfer of the topological singularity from the zeroth-order channel to the -*N*th-order radiation channel (see the Supplemental Material [30]). As shown in Fig. 3(c), the identical Q-factors across different BZs confirm the preservation and channel hopping of the topological confinement.

Beyond discrete topological shift, the modulation depth provides a dynamic degree of freedom to tailor the radiative properties of quasi-BICs without altering the spatial geometry. Figure 3(d) presents the evolution of the Q-factor under varying modulation depths within the second BZ. As the modulation depth decreases from 0.2 to 0.01, the Q-factor exhibits an order-of-magnitude enhancement across the entire momentum band. Physically, the modulation depth determines the coupling strength between the Floquet modes and the radiation continuum. Weaker temporal modulation suppresses coupling efficiency, thereby quenching radiative leakage and globally boosting wave confinement.

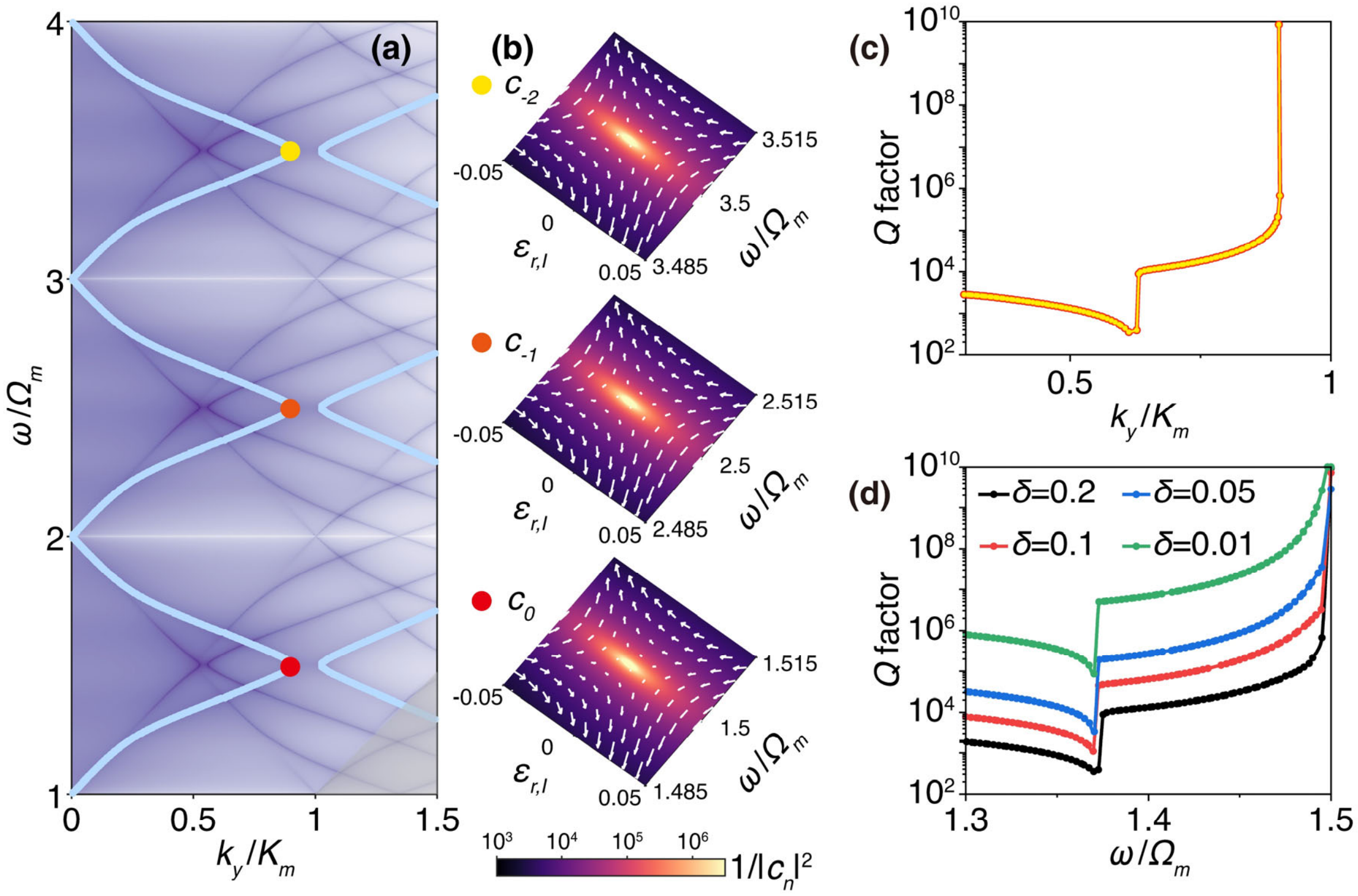

FIG. 3. The BIC in higher-order BZs and their topological evolution. (a) Band structure of the time grating in the 2nd to 4th BZs. (b) The vector field of the far-field radiation around the BICs near the momentum bandgaps in different BZs. The background shows the reciprocal of the square of the radiation amplitude. The panels from bottom to top correspond to the 0th, −1st, and −2nd order radiation amplitudes, respectively. (c) The Q-factor as a function of the transverse wavevector for different BZs, where the red, orange, and yellow lines correspond to the 2nd to 4th BZs, respectively. (d) The Q-factor as a function of frequency in the 2nd BZ at different modulation depths, where the black, red, blue, and green lines correspond to modulation depths of 0.2, 0.1, 0.05, and 0.01, respectively.

## III. CONCLUSIONS

To conclude, this work challenges the conventional paradigm of BIC engineering by demonstrating that spatially localized BICs can be realized without spatial patterning at least in plane, simply by replacing in-plane inhomogeneity with time modulation. Remarkably, this substitution goes beyond a straightforward manifestation of space-time duality, endowing BICs with distinctive intrinsic properties that are generally absent in conventional spatial gratings, including continuous ring-shaped distributions in momentum space and equidistant eigenfrequencies. These unique features not only offer new opportunities to enhance the performance of existing BIC-based devices but also substantially expand their application landscape. For instance, the continuous azimuthal degeneracy of BICs in time grating ensures their high Q-factors are intrinsically insensitive to the azimuthal angle of incidence. Moreover, the equidistant frequency components of BICs in a time grating provide a promising route toward BIC-mediated frequency-comb lasing.

Because the quantity that now controls radiative loss is a modulation depth rather than a nanoscale geometric gap, high-Q resonances become dynamically reconfigurable after fabrication instead of being fixed by it. The substitution of temporal modulation for in-plane patterning is available in microwave metasurfaces with varactor-loaded elements, in acoustic metamaterials with programmable time-varying compressibility [33,34] and in elastic and quantum wave systems where time modulation has already been implemented [35,36].

While the present work focuses on BICs emerging near the edges of momentum bandgaps, a much richer landscape of temporally engineered BICs remains unexplored. Several fundamental questions naturally arise: can combined spatial and temporal modulation enable the unidirectional excitation of BICs? Can multiple BICs in a time grating be merged to form higher-order BICs with enhanced robustness? Our work thus establishes time modulation as a new paradigm for BIC engineering, opening the door to a largely unexplored family of bound states in time-varying wave systems.

## ACKNOWLEDGMENTS

We thank Prof. John B. Pendry (Imperial College London), Prof. Meng Xiao (Wuhan University) and Prof. Xuchen Wang (Harbin Engineering University) for helpful discussions and scientific guidance. This work is supported by the National Key Research and Development Program of China (2022YFA1404903), National Natural Science Foundation of China (Grant No. 12404363, 12574342), Natural Science Foundation of Jiangsu Province (Grant No. BK20241374), Jiangsu Double Innovation Team Program (JSSCTD20250044), and Fundamental Research Funds for the Central Universities, NUAA (No. NF2026002).

## DATA AVAILABILITY

The data supporting this study’s findings are available within the Letter.

---

[1] C. W. Hsu, B. Zhen, A. D. Stone, J. D. Joannopoulos, and M. Soljačić, Bound states in the continuum, Nat. Rev. Mater. **1**, 16048 (2016).

[2] J. T. Wang, P. Tonkaev, K. Koshelev, F. Lai, S. Kruk, Q. Song, Y. Kivshar, and N. C. Panoiu, Emerging landscape of photonic bound states in the continuum for next-generation metadevices, Opto-Electron. Adv. **9**, 250224 (2026).

[3] L. Huang, S. Li, C. Zhou, H. Zhong, S. You, L. Li, Y. Cheng, and A. E. Miroshnichenko, Realizing ultrahigh-Q resonances through harnessing symmetry-protected bound states in the continuum, Adv. Funct. Materials **34**, 2309982 (2024).

[4] M. B. De Paz and P. A. Huidobro, Bound states in the continuum in subwavelength emitter arrays, Phys. Rev. Research **5**, 033108 (2023).

[5] X. Ni, Y. Liu, B. Lou, M. Zhang, E. L. Hu, S. Fan, E. Mazur, and H. Tang, Three-dimensional reconfigurable optical singularities in bilayer photonic crystals, Phys. Rev. Lett. **132**, 073804 (2024).

[6] B. Zhen, C. W. Hsu, L. Lu, A. D. Stone, and M. Soljačić, Topological nature of optical bound states in the continuum, Phys. Rev. Lett. **113**, 257401 (2014).

[7] Y. Zhang, A. Chen, W. Liu, C. W. Hsu, B. Wang, F. Guan, X. Liu, L. Shi, L. Lu, and J. Zi, Observation of polarization vortices in momentum space, Phys. Rev. Lett. **120**, 186103 (2018).

[8] C. Huang et al., Ultrafast control of vortex microlasers, Science **367**, 1018 (2020).

[9] H. Zhong, Y. Yu, Z. Zheng, Z. Ding, X. Zhao, J. Yang, Y. Wei, Y. Chen, and S. Yu, Ultra-low threshold continuous-wave quantum dot mini-BIC lasers, Light Sci. Appl. **12**, 100 (2023).

[10] Andreas Tittl, A. Leitis, M. Liu, F. Yesilkoy, D.-Y. Choi, D. N. Neshev, Y. S. Kivshar, and Hatice Altug, Imaging-based molecular barcoding with pixelated dielectric metasurfaces, Science **360**, 1105 (2018).

[11] J. Hu et al., Rapid genetic screening with high quality factor metasurfaces, Nat. Commun. **14**, 4486 (2023).

[12] J. Wang, L. Shi, and J. Zi, Spin Hall effect of light via momentum-space topological vortices around bound states in the continuum, Phys. Rev. Lett. **129**, 236101 (2022).

[13] J. Wang, X. Wang, Z. Wu, X. Zhao, S. Wu, L. Shi, Y. Kivshar, and J. Zi, Inherent spin-orbit locking in topological lasing via bound state in

the continuum, Phys. Rev. Lett. **134**, 133802 (2025).

[14] K. Koshelev, S. Kruk, E. Melik-Gaykazyan, J.-H. Choi, A. Bogdanov, H.-G. Park, and Y. Kivshar, Subwavelength dielectric resonators for nonlinear nanophotonics, Science **367**, 288 (2020).

[15] K. Koshelev, Y. Tang, K. Li, D.-Y. Choi, G. Li, and Y. Kivshar, Nonlinear metasurfaces governed by bound states in the continuum, ACS Photonics **6**, 1639 (2019).

[16] T. Liu, M. Qin, J. Qiu, X. Tu, H. Qiu, F. Wu, T. Yu, Q. Liu, and S. Xiao, Polarization-independent enhancement of third-harmonic generation empowered by doubly degenerate quasi-bound states in the continuum, Nano Lett. **25**, 3646 (2025).

[17] M. Kang, T. Liu, C. T. Chan, and M. Xiao, Applications of bound states in the continuum in photonics, Nat. Rev. Phys. **5**, 659 (2023).

[18] J. Yu, W. Yao, M. Qiu, and Q. Li, Free-space high-Q nanophotonics, Light Sci. Appl. **14**, 174 (2025).

[19] A. P. Joseph, M. V., and H. N. S. Krishnamoorthy, Symmetry-broken quasi-bound states in the continuum dielectric metasurfaces, Advances in Physics: X **11**, 2725016 (2026).

[20] Y. Zeng, G. Hu, K. Liu, Z. Tang, and C.-W. Qiu, Dynamics of topological polarization singularity in momentum space, Phys. Rev. Lett. **127**, 176101 (2021).

[21] A. Canós Valero, Z. Sztranyovszky, E. A. Muljarov, A. Bogdanov, and T. Weiss, Exceptional bound states in the continuum, Phys. Rev. Lett. **134**, 103802 (2025).

[22] E. Galiffi, R. Tirole, S. Yin, H. Li, S. Vezzoli, P. A. Huidobro, M. G. Silveirinha, R. Sapienza, A. Alù, and J. B. Pendry, Photonics of time-varying media, Adv. Photonics **4**, 014002 (2022).

[23] Y. Yu, H. Hu, Q. Yang, L. Zou, D. Liu, H. C. Zhang, and Y. Luo, Fundamentals and applications of time-varying media: a review, Appl. Phys. Rev. **13**, 041312 (2026).

[24] H. Li, S. Yin, E. Galiffi, and A. Alù, Temporal parity-time symmetry for extreme energy transformations, Phys. Rev. Lett. **127**, 153903 (2021).

[25] L. Zhang et al., Space-time-coding digital metasurfaces, Nat. Commun. **9**, 4334 (2018).

[26] O. Schiller, Y. Plotnik, O. Segal, M. Lyubarov, and M. Segev, Time-domain bound states in the continuum, Phys. Rev. Lett. **133**, 263802 (2024).

[27] Z. Manzoor, O. Schiller, Y. Plotnik, M. Segev, and D. Peroulis, Experimental observation of time-domain bound states in the continuum, arXiv Preprint **arXiv.2604.10111**, (2026).

[28] P. Garg et al., Photonic time crystals assisted by quasi-bound states in the continuum, Sci. Adv. **12**, eaed4055 (2026).

[29] T. Liu, K. Bai, Y. Zhang, D. Wan, Y. Lai, C. T. Chan, and M. Xiao, Finite barrier bound state, Light. Sci. Appl. **13**, 69 (2024).

[30] See Supplemental Material at XX for detailed theoretical derivations of the dispersion relation and scattering coefficients of a space-homogeneous slab under periodic time modulation, the calculation of far-field polarization, the reappearance of vortices at different Brillouin zones, and formation mechanism of the BIC near the momentum bandgap edge.

[31] J. D. Joannopoulos, S. G. Johnson, J. N. Winn, and R. D. Meade, *Photonic Crystals: Molding the Flow of Light*, Second Edition (Princeton University Press, 2008).

[32] Á. R. Puente-Uriona, M. Modugno, I. Souza, and J. Ibañez-Azpiroz, Computing Floquet quasienergies in finite and extended systems: role of electromagnetic and quantum-geometric gauges, Phys. Rev. B **110**, 125203 (2024).

[33] Z. Liu, X. Zhu, Z.-G. Zhang, W.-M. Zhang, X. Chen, Y.-Q. Yang, R. Peng, M. Wang, J. Li, and H.-W. Wu, Temporal super-cell engineering and acoustic amplification in dispersive phononic time crystals, Nat. Commun. **17**, 7079 (2026).

[34] X. Wang, M. S. Mirmoosa, V. S. Asadchy, C. Rockstuhl, S. Fan, and S. A. Tretyakov, Metasurface-based realization of photonic time crystals, Sci. Adv. **9**, eadg7541 (2023).

[35] G. Trainiti, Y. Xia, J. Marconi, G. Cazzulani, A. Erturk, and M. Ruzzene, Time-periodic stiffness modulation in elastic metamaterials for selective wave filtering: theory and experiment, Phys. Rev. Lett. **122**, 124301 (2019).

[36] Z. Dong, H. Li, T. Wan, Q. Liang, Z. Yang, and B. Yan, Quantum time reflection and refraction of ultracold atoms, Nat. Photonics **18**, 68 (2024).